\documentclass[preprint,12pt]{elsarticle}

\usepackage[T1]{fontenc}
\usepackage{amsmath}
\usepackage{booktabs}
\usepackage[table]{xcolor}
\definecolor{flowsame}{HTML}{9ECAE1}
\definecolor{flowdiff}{HTML}{FDAE6B}
\newcommand{\fs}{\cellcolor{flowsame}}
\newcommand{\fd}{\cellcolor{flowdiff}}
\newcommand{\shadenote}{ Shading: blue, the most common answer (cases 11 and 12: the right one); orange, any other.}
\usepackage{array}
\newcolumntype{L}[1]{>{\raggedright\arraybackslash}p{#1}}
\usepackage{graphicx}
\usepackage{url}
\usepackage[hidelinks]{hyperref}
\usepackage{orcidlink}

\makeatletter
\@namedef{supprefs@s:back}{S4}
\@namedef{supprefs@s:bccc}{S3.4}
\@namedef{supprefs@s:checks}{S1}
\@namedef{supprefs@s:cse}{S3.1}
\@namedef{supprefs@s:dev}{S2}
\@namedef{supprefs@s:errors}{S4.3}
\@namedef{supprefs@s:l2}{S3.3}
\@namedef{supprefs@s:matrix}{S3.5}
\@namedef{supprefs@s:patched}{S2.3}
\@namedef{supprefs@s:prefix}{S4.1}
\@namedef{supprefs@s:registrations}{S3}
\@namedef{supprefs@s:sametraffic}{S2.2}
\@namedef{supprefs@s:sources}{S4.2}
\@namedef{supprefs@s:synth}{S2.1}
\@namedef{supprefs@s:tbrxe}{S3.6}
\@namedef{supprefs@sfig:verdicts}{S1}
\@namedef{supprefs@stab:checks}{S1}
\@namedef{supprefs@stab:errors}{S13}
\@namedef{supprefs@stab:heldout}{S7}
\@namedef{supprefs@stab:l2pairs}{S9}
\@namedef{supprefs@stab:level2}{S8}
\@namedef{supprefs@stab:patchedperf}{S5}
\@namedef{supprefs@stab:patches}{S4}
\@namedef{supprefs@stab:prefix}{S11}
\@namedef{supprefs@stab:registrations}{S6}
\@namedef{supprefs@stab:sametraffic}{S3}
\@namedef{supprefs@stab:sources}{S12}
\@namedef{supprefs@stab:synth}{S2}
\@namedef{supprefs@stab:tbrxe}{S10}
\newcommand{\Sref}[1]{\@ifundefined{supprefs@#1}{\textbf{S??}\@latex@warning{Sref label #1 undefined}}{\@nameuse{supprefs@#1}}}
\makeatother
\begin{document}

\begin{frontmatter}

\title{flowlint: Auditing network intrusion detection datasets from the feature
table alone}

\author{Pekka Pietik{\"a}inen\,\orcidlink{0000-0002-0878-3973}\corref{cor1}}
\cortext[cor1]{Corresponding author.}
\ead{pekka.pietikainen@oulu.fi}
\affiliation{organization={Oulu University Secure Programming Group, University of Oulu},
  addressline={P.O. Box 4500},
  postcode={90014},
  city={Oulu},
  country={Finland}}

\begin{abstract}
Intrusion detection research relies on a few public flow datasets, most
produced by some version of CICFlowMeter. The extractor, its version and
settings are rarely stated, yet each version's faults change what the
columns mean, and users usually have only the released feature table. If a fault's rows follow the labels, a classifier can learn how the traffic
was captured and extracted instead of the attack. I present flowlint, a linter
that tells from the feature table alone which extractor family produced a
dataset, which capture and extractor faults affected how many rows, and
how the file was handled afterwards, such as a spreadsheet re-save. On synthetic flows with one known fault each, eight extractor builds gave the predicted verdicts in all 112 cells. On CIC-IDS2017,
flowlint's count of split-off connection endings is within 0.02\% of the rows
a published re-extraction removed. In a registered analysis of seven public datasets, rows from extractor faults follow the labels in 15 of 17 dataset--flag pairs. In the
corrected CIC-IDS2017, packets longer than an Ethernet frame
appear in 99.98\% of the DoS Hulk and DDoS rows and 12.5\% of the benign
ones, so one column nearly separates those attacks by capture setup. Public NTLFlowLyzer code, with one line re-enabled, reproduces
BCCC-CIC-IDS2017's 2.4 million rows, its doubled web-attack connections included. The
checks tell dataset users what to fix or drop, and give authors a
reason to publish the extractor, its version and settings.
\end{abstract}

\begin{keyword}
network flows \sep intrusion detection datasets \sep CICFlowMeter \sep dataset
provenance \sep measurement
\end{keyword}

\end{frontmatter}

\section{Introduction}\label{sec:intro}

Research on network intrusion detection is evaluated on a small set of public
flow datasets, each produced by an extractor that turned captured packets into
flows. The extractors do not agree on what a flow is, and even one ordinary
TCP connection comes out of them as different rows (Section~\ref{sec:flow}).

CIC-IDS2017 alone appears in 29\% of recent papers, and
CICFlowMeter produced 31\% of the flow-based datasets in a recent survey~\cite{goldschmidt2025survey}. The faults of this extractor are well documented.
About a quarter of the rows in CIC-IDS2017 are the closing packets of
connections that the extractor cut at the first FIN~\cite{engelen2021troubleshooting},
and later work found mislabeled flows, misread packets, miscomputed features and
segmentation-offload artifacts~\cite{liu2022error,lanvin2022errors,rosay2021lycos,huang2026packet,kenyon2023flowrecovery}.
Corrected releases and alternative extractors exist.

A dataset user, however, usually has only the released CSV. ``CICFlowMeter''
names a family rather than a tool, and its members differ in how they cut flows,
what they count, and which timestamps and units they write. Extractors
document their features but not the traffic they handle. Every one I ran
writes IPv4 TCP. UDP, ICMP, IPv6, tunnels and other protocols are written by
some and dropped or misread by others, and I found out which mostly by running
them (Section~\ref{sec:extractor}). Attacks are not confined to IPv4 TCP. About half of the 15,194 Mirai attacks were
UDP or GRE floods~\cite{antonakakis2017mirai}, 14 UDP protocols amplify denial
of service~\cite{rossow2014amplification}, and routers are more than twice as open
to SSH, Telnet and SNMP over IPv6 as over IPv4~\cite{czyz2016backdoor}.
Dataset papers
rarely say which member, which version or which settings were used, and most
users of CIC-IDS2017 still work with the original release and its known errors~\cite{goldschmidt2025survey}.
A recent benchmark of 14 datasets could not tell whether CIC-DDoS2019 is
affected by CICFlowMeter's known errors, and re-extracted it from the
captures~\cite{mondragon2025advanced}.

Without that information, a user cannot tell which of the known faults apply to
a dataset or whether a corrected release would change anything. The rows a fault produced can follow the labels. A classifier
then learns how the traffic was captured and extracted instead of the attack, and
the accuracy it reports does not carry to traffic extracted another
way~\cite{arp2022dos}. A single rule on one column already classifies many intrusion detection
datasets nearly perfectly~\cite{dhooge2023castles}. In seven public datasets such rows follow the labels in 15 of 17 dataset--flag pairs, and in the corrected release of CIC-IDS2017 one
column nearly separates high-rate DoS from benign traffic by how it was captured
(Section~\ref{sec:public}).

The critiques above were possible because their authors had the packet captures
and the extractor's source. A recent preprint concludes that ``datasets released
only as feature tables cannot be audited in this way''~\cite{mashaleh2026survey}.
Goldschmidt and Chud\'a find validation by hand ``time-consuming and dependent
on the availability of experts'' and call for semi-automated methods that detect
common issues~\cite{goldschmidt2025survey}.

This paper shows how much a flow dataset reveals from its feature table alone,
what a detailed comparison of extractors on the same traffic adds, and how
both lead back to fixes in the extractors. I present
flowlint, a linter that answers three questions about a released dataset: which
extractor produced it, which of that extractor's known faults affected it and
how many rows they touched, and what happened to the file afterwards, such as a
spreadsheet or pandas re-save or the concatenation of separate files. I then
ask whether the rows these faults produced follow the dataset's labels or the
hosts that captured the traffic, and I mark where the CSV cannot settle a
question.

The contributions are:
\begin{itemize}
\item flowlint, an open-source linter for flow datasets in CSV or Parquet form,
released with its test captures as a test suite for extractors.
\item Controls with the same traffic through every extractor: a flow-definition
probe on which they all write one row only where a connection ends with an RST, and
synthetic cases on which every verdict matched its prediction.
\item An evaluation on held-out datasets opened only after the checks were
frozen, and on the CIC-IDS2017 captures re-extracted with every extractor,
which tests the checks row by row.
\item Findings in widely used datasets, among them a reproduction of
BCCC-CIC-IDS2017 from public NTLFlowLyzer code, faults included, and oversized
packets that nearly separate high-rate DoS from benign traffic in the corrected
CIC-IDS2017.
\item Guidelines for dataset users and authors, and fixes for the extractor
faults I found, among them Flow::Meter, a native Zeek plugin with
CICFlowMeter's features.
\end{itemize}

This paper is structured as follows. Section~\ref{sec:related} reviews earlier
critiques. Section~\ref{sec:anatomy} describes what a flow is and what the
capture, the extractor and later handling do to it.
Section~\ref{sec:linter} presents flowlint and the method,
Section~\ref{sec:extractors} the extractors, measured on the same traffic, and
Section~\ref{sec:public} the public datasets.
Section~\ref{sec:discussion} discusses what dataset users and authors can do,
and Section~\ref{sec:conclusions} concludes.

\section{Related work}\label{sec:related}
Apruzzese et al.\ set out why artifacts in flow datasets matter to
detection research~\cite{apruzzese2023sok}. The known extractor faults were found by people
who had the packet captures and the extractor's source. Engelen et al.\ found that the extractor ended a
connection at the first FIN and wrote the remaining packets as a new flow~\cite{engelen2021troubleshooting}. Liu et al.\ found segmentation-offloaded
packets with an IP length of zero, which the extractor split into separate
flows~\cite{liu2022error}. Lanvin et al.\ reported packets out of order and
duplicated~\cite{lanvin2022errors}, Rosay et al.\ ARP frames read as IPv4~\cite{rosay2021lycos}, and Huang et al.\ packet-length features computed over
segment payloads~\cite{huang2026packet}. Kenyon et al.\ noted anomalous FIN
counts in passing and proposed a new extractor~\cite{kenyon2023flowrecovery}.

Auditing the CSV itself is not new. Flood et al.\ catalogue data design
smells, such as unclear labeling logic and features with outsized importance,
per attack class and with minimal reference to the captures~\cite{flood2024smells}. Their audit looks at how a dataset was designed. D'hooge et al.\ find that in
many of 17 datasets a rule on a single feature classifies nearly perfectly.
They put it down to too little variability in the data, without tracing where
it comes from~\cite{dhooge2023castles}. flowlint looks at the
tooling behind the file, from the extractor and its faults to later edits such as a
spreadsheet re-save. I tested it against controls and on held-out data.

Surveys describe the same gap from the user's side. Ashraf and Masoodi rate
124 datasets on their documentation, including whether the captures and the
extractor are available~\cite{ashraf2026survey}, and Kenyon et al.\ ask whether
the datasets are fit for purpose~\cite{kenyon2020fit}. A dataset that rates well
can be checked; Section~\ref{sec:heldout} shows, for CSE-CIC-IDS2018, what
checking its released files finds.

\section{Anatomy of flow dataset artifacts}\label{sec:anatomy}\label{sec:mechanisms}
Before anyone trains on a flow dataset, it has passed through the capture,
an extractor with its own definition of a flow, and whatever handled the file
afterwards. This section starts from the definition, since the other layers
are read against it, and then follows the data from the capture to the file.
The checks of Section~\ref{sec:linter} follow the same layers.

\begin{table}[tbp]
\centering
\caption{Extractors run in this study, and the labels used for them.}
\label{tab:extractors}
\footnotesize
\begin{tabular}{@{}lL{0.43\textwidth}L{0.33\textwidth}@{}}
\toprule
Label & Extractor & Version and settings \\
\midrule
\multicolumn{3}{@{}l}{\emph{CICFlowMeter and its forks}} \\
V3 & CICFlowMeter V3.0, the public build closest to the one behind CIC-IDS2017 & rebuilt from 50d668d (2018) \\
V4 & CICFlowMeter V4 & stock 98a5eba, IPv6 on \\
V4+ & CICFlowMeter V4, patched: V4 with my IPv6 fixes & \\
H & Huang et al.: their line, built on Engelen et al.'s and Liu et al.'s fork~\cite{huang2026packet} & 59fe291 as released, IPv6 off \\
H+ & Huang et al., patched: H with my IPv6, memory and FIFO-input fixes & reference build \\
\midrule
\multicolumn{3}{@{}l}{\emph{Its reimplementation and successor}} \\
Py & Python port~\cite{le2025cicflowmeterpy} & 0.5.0 \\
NTL & NTLFlowLyzer~\cite{shafi2024ntlflowlyzer} & d99cd53 (May 2026); NTL 120~s: maximum flow duration 120~s \\
\midrule
\multicolumn{3}{@{}l}{\emph{Outside the family}} \\
NFM & NetFlowMeter~\cite{netflowmeter} & 2b8b26e \\
nfstream & nfstream~\cite{aouini2022nfstream} & 6.6.0 \\
Argus & Argus~\cite{argus} & records aggregated per 5-tuple (\texttt{racluster}) \\
Zeek & Zeek~\cite{paxson1999bro} & 8.2.0 \\
zeek-flowmeter & zeek-flowmeter~\cite{zeekflowmeter}, CICFlowMeter's features as a Zeek script & 047f297 (2020) \\
\bottomrule
\end{tabular}
\end{table}

\subsection{What a flow is}\label{sec:flow}
Flow records grew out of router engineering. Cisco's NetFlow, patented in 1996~\cite{kerr2001netflow}, kept a small cache entry per stream of packets to speed
up switching, and flushed entries on close, on idle, on timeout and when the
cache filled, whether or not the traffic had ended~\cite{hofstede2014flow}.
IPFIX standardized the export but leaves the flow itself to each meter~\cite{rfc7011}. Flows have since become a data source for analytics and
machine learning, while each extractor's keys, timeouts and termination rules
still decide where one flow ends and the next begins, so the same traffic
gives different flows in different extractors~\cite{mondragon2025advanced}.
Section~\ref{sec:probe} measures how far they differ.

Ideally a flow would be one record per communication context between two
hosts, such as a TCP connection from its first packet to its close. In practice
some timeout is needed. UDP and ICMP never close, and a meter that runs live
holds every open flow in memory until it ends. A router has little memory, so
it exports a flow that has lasted too long (the active timeout) or gone silent
(the idle timeout) and starts a new one if the connection goes
on~\cite{hofstede2014flow}. The active timeout has the largest effect.
CICFlowMeter kept it, at 120~s. A
connection longer than that is split into several rows. Every row after the first starts without a SYN, and durations pile up at 120~s. Other rules split
connections too, some of them faults (Section~\ref{sec:extractor}). I call such
a connection split, and each of its rows after the first a piece. Zeek ends a connection
only when it closes or falls silent, so it writes one row per connection. The
timeout decides what every duration and count in a row covers, so flowlint
measures it from the rows (checks F3 and D1).

\subsection{The capture}\label{sec:capture}

The capture decides which packets the extractor sees, and in what form. The
literature has treated its effects as extractor bugs, one at a time. Liu et al.\
found that packets from an interface performing TCP segmentation offload could
carry an IP length of zero, so the extractor dissected them wrongly and wrote
them as separate flows with ports set to zero. They fixed the dissection~\cite{liu2022error}. The fix leaves the merged packets themselves in place, and
every release of CIC-IDS2017 keeps rows with a packet longer than the 1,514
bytes of an Ethernet frame (Section~\ref{sec:level2}).

Such packets cannot cross an
Ethernet link. They appear when a host merges segments before the capture sees
them, through segmentation offload when the capturing host sends or receive
offload when it receives, or when the network uses jumbo frames. Which hosts do
this depends on their drivers and settings, so the packet sizes record where
and how the traffic was captured. A testbed whose attacks come from a few
machines then ties that record to the labels, and packet counts, mean and
maximum lengths, and inter-arrival times all inherit it. This tie between capture and labels is why I added row-level checks against both labels and hosts (Section~\ref{sec:level2}).

Other capture effects work the same way. Splitting a capture into hourly
files cuts every connection that spans a file boundary, unless the files are
joined before extraction. Packets timestamped out of order, for example by
several interfaces combined into one capture, give flows a negative duration or
an inverted direction~\cite{liu2022error,lanvin2022errors}. A snap length cuts packets short. Some of InSDN's public captures keep 96 bytes per packet, so
its byte features come partly from truncated packets. None of these is a fault
of the extractor, and a corrected extractor removes none of them.

Merging captures from several points into one file, before extraction, shows
up in the CSV as well. Capture points that overlap record some packets twice, which
appears as one-way two-packet flows whose packets share one timestamp. Clocks
that differ between capture hosts give negative durations and inverted
directions, and capture settings that differ between hosts leave oversized or
truncated packets on some hosts only. The CSV cannot tell whether a merged
capture recorded a packet twice or the extractor counted it twice, as the Python
port does with the first packet of a flow.

\subsection{The extractor}\label{sec:extractor}
CICFlowMeter was written for the CIC datasets and turns packet captures into
bidirectional flows with about 80 statistical features~\cite{lashkari2017tor,sharafaldin2018toward}. The V3 build produced
CIC-IDS2017. Later code from the same group (V4) changed the flow logic and the
output format. Engelen et al.\ forked it to fix the way it cut connections~\cite{engelen2021troubleshooting}, and Liu et al.\ extended that fork and
relabeled CIC-IDS2017 and CSE-CIC-IDS2018 with it~\cite{liu2022error}. Huang et
al.\ built on Liu et al.'s version and corrected features whose values did not
match their names~\cite{huang2026packet}. A Python port~\cite{le2025cicflowmeterpy} reimplements the
tool and writes a subset of V3's columns under slightly different names.

CICFlowMeter's original author has since published a new Python extractor,
NTLFlowLyzer, with its own feature set and column names, and flow timeouts
far longer than CICFlowMeter's 120~s~\cite{shafi2024ntlflowlyzer}. The
CICFlowMeter repository now answers bug reports by pointing to it: ``We recognize
that CICFlowMeter has some issues with generating flows from PCAPs, so we decided
to develop a new package''~\cite{cicflowmeter2025issue174}.

Table~\ref{tab:extractors} lists the extractors I ran and the labels used for
them in the rest of this paper. Besides the Java CICFlowMeter and its forks, they
include the Python port and NTLFlowLyzer, which reimplement or replace it without
its code, and five extractors from outside the family that serve as references: NetFlowMeter~\cite{netflowmeter}, nfstream~\cite{aouini2022nfstream}, Argus~\cite{argus}, Zeek~\cite{paxson1999bro} and zeek-flowmeter~\cite{zeekflowmeter}. Router and switch
exporters (NetFlow, IPFIX) were not tested.

Beyond its flow definition (Section~\ref{sec:flow}), the extractor's own faults differ between members of the family, and
Table~\Sref{stab:synth} of the supplementary material gives them per member. The faults fall into five groups: IPv6
dropped or misread (V3 and stock V4 skip it by default, and V4 with IPv6 on
never reads its TCP flags), frames read as the wrong protocol (ARP frames as
IPv4 rows in CIC-IDS2017~\cite{rosay2021lycos}), traffic not decoded (tunnels,
fragments, and routing protocols written as protocol 0), flows cut in the wrong
place (at the first FIN in V3~\cite{engelen2021troubleshooting}, at retried
connection attempts in newer versions), and broken
counters (V3's SYN and FIN counts). Which traffic each extractor writes at all
is measured in Section~\ref{sec:coverage}.

\subsection{Post-processing}\label{sec:postproc}
A released CSV is often not the extractor's output but a later copy of it, and
each tool that handled the file leaves traces. A pandas re-save leaves its index as a first column
and writes integers as \texttt{29999000.0}. Java writes large doubles as
\texttt{2.9999E7}, a spreadsheet as \texttt{2.9999E+07}, sometimes rounded to
three significant digits (\texttt{3.00E+07}). A spreadsheet also caps files at
1,048,575 rows and drops seconds from dates. Concatenated files show changes in
line endings, repeated headers, and clocks that restart where two pieces were joined. Checks H1--H7
look for these traces, and Section~\ref{sec:heldout} reports what
they found.

\section{flowlint and method}\label{sec:linter}
\subsection{The checks}\label{sec:checks}
flowlint reads a flow dataset in CSV or Parquet form and maps the header names
of all CICFlowMeter lineages onto one view. Each check is one SQL query, run with
DuckDB, and returns a verdict (fire, info, clean or n/a), the counts behind it,
and a message that says what happened to the traffic, such as ``connections cut
at the first FIN''. A check that needs a column the dataset lacks reports n/a.

The checks do two things. Some infer the flow definition the extractor used, as
far as it leaves traces in the rows: the lineage, the flow timeout, and the
time and length units (Section~\ref{sec:flow}). The others look for the faults
of Section~\ref{sec:anatomy}, in the capture, the extractor and the file.
Section~\Sref{s:checks} of the supplementary material lists every check with the identifier used in the text,
numbered by type: F for fingerprints of the lineage, C for the capture, D for the
flow definition, V for traffic missing, E for extractor errors, H for file
handling and G for the generic checks; the file-handling checks are exploratory
in this paper.

The lineage of a dataset follows from its header names, timestamp format, and
time and length units. V3 writes 12-hour timestamps without an AM/PM marker,
stock V4 adds the marker, and the Python port uses snake-case names. Checks that
assume the CICFlowMeter flow logic run only on CICFlowMeter-like lineages. The
generic checks (encoding, file format, duplicates, post-processing) run on every
input, and those that read the raw bytes only on CSV files. Zeek logs get their own checks for file boundaries, capture loss and
flipped direction.

The linter sees only what reached the CSV. Traffic the extractor dropped, such
as IPv6 in V3 or one-packet flows, shows up only as an absence, and a tunnel's
contents not at all.

\subsection{Two levels}\label{sec:levels}
The checks work at two levels. Level~1 is the checks themselves, one verdict per
check and dataset from the whole file. Level~2 asks whether the rows a fault
produced follow the labels or the hosts.

An extractor fault matters to a dataset user when the rows it produced are
labeled differently from the rest, because a model can then learn the fault
instead of the attack. For Level~2, l2flags.py turns seven checks into nine
row-level flags and compares each flag with the labels, with every source and
destination host, and with every /24 or /64 network. The network only stands in
for a capture segment, whose size the CSV does not give.

The split flag, the row-level form of E7, marks a row that looks like a piece of
a split connection: TCP, at most four packets, no SYN, on a 5-tuple already
written, and, since flowlint v4.0, starting within 5~s of the previous row's end there. Only
the packet capture can say whether a flagged row really is a piece.

Two rules decide whether a flag follows the labels. Both were registered at
osf.io/qtynj before the Level~2 analysis was run. For each label, the share of
its rows that carry a flag is compared with the share among all other labels.
Rule~1 calls a difference clear when one share is at least twice or at most half
the other and the two are at least one percentage point apart. Rule~2 asks
whether attacks are at least five points more common among flagged rows than
among the rest. Labels and hosts with fewer than 1,000 rows are not judged. The
thresholds are conventions. With millions of rows, significance tests would call
every difference significant, so none are used. Table~\Sref{stab:l2pairs} of the
supplementary material gives every pair's shares, risk ratios and risk
differences with 95\% intervals, so other thresholds can be applied.

\subsection{Development and held-out data}\label{sec:method}
The work was a sequence of frozen-release evaluations: find known faults in the literature,
build checks on data where they should exist, freeze them, predict their verdicts on a dataset not yet opened, open it, and carry what it
taught into the next release. Checks for an extractor cannot be written before its output has been seen, hence a sequence rather than one frozen release. The development data were the synthetic cases;
LSPR23 and LSPR24~\cite{dijk2024lspr23,dijk2025lspr24}, flow datasets from a live-fire cyber defense exercise; the original and corrected CIC-IDS2017; one day of LYCOS-IDS2017~\cite{rosay2021lycos}; TRUSTLab~\cite{villafranca2026trustlab,cano2026trustlab}; and a non-public
exercise capture. Before each held-out dataset was opened, the checks were
frozen as a tagged release and the expected verdicts were recorded on OSF. The Level~2 analysis was registered before it was run, on datasets already opened for Level~1.
Results that no record covers are marked exploratory. A full description, with
every prediction, its outcome and the errors I found in my own analysis, is
in the supplementary material (Sections~\Sref{s:registrations}
and~\Sref{s:back}).

\section{Extractors}\label{sec:controls}\label{sec:results}\label{sec:extractors}
This section measures the extractors themselves: what each calls a flow, which
traffic each writes, how they compare on the same traffic, and what fixing them
changes. The synthetic cases and the shared traffic double as controls for the
checks.

\subsection{What a flow is, by extractor}\label{sec:probe}
I built a probe of 12 cases, each asking one question, to measure how far the
definitions of Section~\ref{sec:flow} differ. Its 100 packets in two capture files
went through twelve configurations of the extractors in
Table~\ref{tab:extractors} (Table~\ref{tab:flowdef}). Case 1 is an 8-packet
connection with a FIN each way, case 6 the same over IPv6, and case 12 a
20-packet connection cut into two capture files, each extracted separately.
Stock V4 writes case 6 whole only because it reads no TCP flags over IPv6 and never sees the FIN. With my fixes it drops the final ACK there too.
zeek-flowmeter and Flow::Meter, my compiled Zeek plugin with CICFlowMeter's
features (Section~\ref{sec:patchedres}), write Zeek's rows, and Argus aggregates its
records per 5-tuple over the capture.

Six cases should get the same answer from any extractor. A connection closed
normally or by an RST is one row, a lone packet is a flow, and nothing is
dropped for being UDP, ICMP or IPv6. Only the RST close gets one row from every extractor, and the Python port adds a packet even there. A
normal close is one row, one row without its final ACK (stock V4), two rows
split at the first FIN (V3), or two rows with the final ACK alone
(NTLFlowLyzer). V3 and V4 write no lone packets, and six configurations write
no IPv6.

Four cases depend on the definition, and there the answers may differ. A 300~s
connection is one row in Zeek, nfstream and Argus and three in the CICFlowMeter
family, cut by its 120~s timeout. Three SYN-to-RST attempts on one 5-tuple are
three rows or one, and a 400~s pause ends a flow or does not. Dataset papers
rarely state these choices. flowlint recovers the ones that leave traces in the
CSV, such as the flow timeout.

Two cases ask which end is the client. Without a handshake, every extractor
takes the sender of the first packet as the client, so a connection seen
mid-stream is reversed, and so is the part of a connection that continues into
the next capture file. Only Zeek uses the port as a hint, and with the server on
port 80 instead of 50000 it gets both right.

\begin{table}[tbp]
\centering
\caption{Rows written for each case of the flow-definition probe.}
\label{tab:flowdef}
\footnotesize
\setlength{\tabcolsep}{1.9pt}
\begin{tabular}{lcccccccccccccc}
\toprule
 & \multicolumn{6}{c}{Should agree} & \multicolumn{4}{c}{Depends on definition} & \multicolumn{4}{c}{Direction} \\
\cmidrule(lr){2-7}\cmidrule(lr){8-11}\cmidrule(lr){12-15}
 & & & & & & & & & & & \multicolumn{2}{c}{port 80} & \multicolumn{2}{c}{port 50000} \\
\cmidrule(lr){12-13}\cmidrule(lr){14-15}
Extractor & 1 & 2 & 3 & 4 & 5 & 6 & 7 & 8 & 9 & 10 & 11 & 12 & 11 & 12 \\
 & \rotatebox{90}{FIN close} & \rotatebox{90}{RST close} & \rotatebox{90}{lone SYN} & \rotatebox{90}{lone UDP} & \rotatebox{90}{ICMP} & \rotatebox{90}{IPv6} & \rotatebox{90}{SYN retries} & \rotatebox{90}{UDP again} & \rotatebox{90}{300~s} & \rotatebox{90}{400~s pause} & \rotatebox{90}{mid-stream} & \rotatebox{90}{two files} & \rotatebox{90}{mid-stream} & \rotatebox{90}{two files} \\
\midrule
V3 & \fd\textbf{2r} & \fs 1 & -- & -- & \fs 1 & -- & \fd\textbf{1} & \fs 2 & \fd\textbf{4r} & \fd\textbf{3r} & \fd\textbf{1r} & \fd\textbf{3r} & \fd\textbf{1r} & \fd\textbf{3r} \\
V4 & \fd\textbf{1$-$} & \fs 1 & -- & -- & \fs 1 & \fs 1$^*$ & \fs 3 & \fs 2 & \fd\textbf{3$-$} & \fd\textbf{2$-$} & \fd\textbf{1r} & \fd\textbf{3r} & \fd\textbf{1r} & \fd\textbf{3r} \\
H & \fs 1 & \fs 1 & \fs 1 & \fs 1 & \fs 1 & -- & \fs 3 & \fs 2 & \fd\textbf{3} & \fs 2 & \fd\textbf{1r} & \fd\textbf{2r} & \fd\textbf{1r} & \fd\textbf{2r} \\
H+ & \fs 1 & \fs 1 & \fs 1 & \fs 1 & \fs 1 & \fs 1 & \fs 3 & \fs 2 & \fd\textbf{3} & \fs 2 & \fd\textbf{1r} & \fd\textbf{2r} & \fd\textbf{1r} & \fd\textbf{2r} \\
Py & \fd\textbf{1+} & \fd\textbf{1+} & \fd\textbf{1+} & \fd\textbf{1+} & -- & -- & \fd\textbf{1+} & \fd\textbf{2+r} & \fd\textbf{3+r} & \fd\textbf{2+} & \fd\textbf{1+r} & \fd\textbf{2+r} & \fd\textbf{1+r} & \fd\textbf{2+r} \\
NFM & \fs 1 & \fs 1 & \fs 1 & \fs 1 & \fs 1 & -- & \fs 3 & \fs 2 & \fd\textbf{3} & \fs 2 & \fd\textbf{1r} & \fd\textbf{2r} & \fd\textbf{1r} & \fd\textbf{2r} \\
NTL & \fd\textbf{2} & \fs 1 & \fs 1 & -- & -- & -- & \fs 3 & -- & \fd\textbf{2} & \fs 2 & \fd\textbf{1r} & \fd\textbf{3r} & \fd\textbf{1r} & \fd\textbf{3r} \\
NTL 120~s & \fd\textbf{2} & \fs 1 & \fs 1 & -- & -- & -- & \fs 3 & -- & \fd\textbf{4r} & \fd\textbf{3} & \fd\textbf{1r} & \fd\textbf{3r} & \fd\textbf{1r} & \fd\textbf{3r} \\
nfstream & \fs 1 & \fs 1 & \fs 1 & \fs 1 & \fs 1 & \fs 1 & \fd\textbf{1} & \fs 2 & \fs 1 & \fs 2 & \fd\textbf{1r} & \fd\textbf{2r} & \fd\textbf{1r} & \fd\textbf{2r} \\
Argus & \fs 1 & \fs 1 & \fs 1 & \fs 1 & \fs 1 & \fs 1 & \fd\textbf{1} & \fd\textbf{1} & \fs 1 & \fd\textbf{1} & \fd\textbf{1r} & \fd\textbf{2r} & \fd\textbf{1r} & \fd\textbf{2r} \\
Zeek, zeek-flowmeter & \fs 1 & \fs 1 & \fs 1 & \fs 1 & \fs 1 & \fs 1 & \fs 3 & \fs 2 & \fs 1 & \fs 2 & \fs 1 & \fs 2 & \fd\textbf{1r} & \fd\textbf{2r} \\
\bottomrule
\multicolumn{15}{@{}p{0.97\textwidth}@{}}{Cells: the number of rows; $-$/+: packets missing or extra; r: a row starts at the server; --: no row. Bold: an answer other than the most common among the extractors that wrote a row (cases 11 and 12: other than the right one). The last row counts as two extractors.\shadenote{} *: right only through a fault (Section~\ref{sec:probe}). Labels as in Table~\ref{tab:extractors}.} \\
\end{tabular}
\end{table}

\subsection{Which traffic each extractor writes}\label{sec:coverage}
Extractors rarely document which traffic they write at all.
Table~\ref{tab:coverage} gives it from my test captures. Every extractor
writes IPv4 TCP, and beyond that each one differs. CICFlowMeter never fully supported IPv6. V3 and Huang et al.'s release read IPv4 only, and V4 reads IPv6
only when enabled, and then misses the TCP flags, gets the UDP header length
wrong, and writes millisecond timestamps used as microseconds. The Python port adds a packet to
every row. zeek-flowmeter counts IPv6 extension headers as payload, and on
truncated packets also any TCP header it could not parse. Zeek writes no
connection for ICMPv6 error messages, though it does for ICMP errors, which is
its definition rather than a fault.

\begin{table}[tbp]
\centering
\caption{What each extractor writes, from the test captures.}
\label{tab:coverage}
\footnotesize
\setlength{\tabcolsep}{2.5pt}
\begin{tabular}{@{}lccccccll@{}}
\toprule
Extractor & UDP & ICMP & IPv6 & 1 packet & VLAN & QinQ & Tunnels & Truncated \\
\midrule
V3 & yes & 0 & -- & -- & yes & yes & outer & captured \\
V4 & yes & 0 & faulty & -- & yes & yes & outer & captured \\
H & yes & yes & -- & yes & yes & yes & outer & partly \\
Py & yes & -- & -- & faulty & -- & -- & VXLAN outer & partly \\
NTL & -- & -- & -- & TCP only & yes & yes & -- & captured \\
NFM & yes & yes & -- & yes & -- & -- & VXLAN outer & captured \\
nfstream & yes & yes & yes & yes & yes & -- & 2 of 4 inner & IP \\
Argus & yes & yes & yes & yes & yes & -- & 1 of 4 inner & IP \\
Zeek & yes & yes & yes & yes & yes & yes & inner & IP \\
zeek-fm & yes & yes & partly & yes & yes & yes & inner & faulty \\
\bottomrule
\multicolumn{9}{@{}p{0.97\textwidth}@{}}{yes: as it should be; --: not written; 0: with the protocol left zero; faulty: with wrong values, left zero (fields never read) or computed wrong; partly: only some values right; outer, inner: the tunnel's own flow, or the connection inside it (GRE, IP-in-IP, VXLAN, 6in4). Truncated: where packet lengths come from when the capture keeps only the first bytes of each packet (IP: the IP header; captured: the bytes kept). zeek-fm: zeek-flowmeter. Flow::Meter writes what Zeek writes.} \\
\end{tabular}
\end{table}

\subsection{Controls: synthetic cases and the same traffic}\label{sec:samet}
Two controls test the checks against known answers: synthetic flows with a
known fault in each, and the same real traffic through eleven extractor configurations. The
flow-definition probe of Section~\ref{sec:probe} is the third.

\emph{Synthetic cases.} Each of 44 cases exercises one mechanism of
Section~\ref{sec:mechanisms}, for example a connection closed with a FIN, a lone
SYN, an IPv6 connection, or a 300~s connection with an exchange every 30~s. Each
case was injected 500 times with documentation addresses, 22,000 flows in all,
and run through the eleven configurations. For eight builds (V3, V4, V4+, H, two builds of H+, Py and NFM), the mechanism predicts the verdict of 14 checks, 112 cells in all
(Table~\Sref{stab:synth} of the supplementary material). The first pass disagreed in seven cells. Six were
linter bugs, fixed in four places before the checks were frozen, and one was a
wrong prediction (the Python port computes a duration from the earliest and
latest packet, so disordered input cannot make it negative). After the fixes,
all 112 cells agree.

\emph{Mixed into real traffic.} In 100~MB of a public MAWI backbone trace~\cite{cho2000mawi}, 4,400
such canaries produced the same per-case signatures as alone in ten of the
eleven configurations. The exception, the Python port, cuts flows by wall-clock
time, so its output depends on how fast it runs.

\subsection{NTLFlowLyzer}\label{sec:ntl}
NTLFlowLyzer~\cite{shafi2024ntlflowlyzer}, the replacement the CICFlowMeter
repository points to, was run on the same inputs (exploratory).

\emph{Missing traffic.} It writes rows for IPv4 TCP only. No UDP, ICMP or IPv6
flow appears, and its code has no IPv6 path at all. The maintainers paused UDP
in 2024 because UDP flows cannot be defined like TCP ones~\cite{ntlflowlyzer2024issue22}.

\emph{Where flows end.} It keeps one-packet flows and does not cut long
connections, but it still writes the closing ACK of a connection as a flow of
its own. It tests whether a flow has ended when the next packet arrives, before
adding it, so once both FINs are seen the final ACK starts a new flow. A single
eight-packet connection comes out as a seven-packet and a one-packet row. The
split was reported upstream in April 2025, and the first author confirmed it
and promised a fix~\cite{ntlflowlyzer2025issue29}, but the code I ran, from May
2026, still splits.

Its default maximum flow duration, 120,000~s, is CICFlowMeter's 120~s flow
timeout written in milliseconds and read as seconds. Its idle timeout, 5,000~s,
carries CICFlowMeter's 5~s activity threshold the same way, a value
CICFlowMeter uses only to separate active from idle periods, never to end a
flow. A late first packet still gives a negative duration.

\emph{Time in the features.} About 200 of its 347 columns are new statistics,
such as medians, modes and skewness, over the same packet series. Those I
recomputed for a multi-packet flow are right, but for a one-packet flow every
inter-arrival statistic is the packet's capture time, because the function that
computes the gaps returns the timestamps themselves when there is no gap. On
the MAWI slice that is 86\% of its rows. A model trained on such a dataset can
read the time of day, and with it any attack schedule, from an inter-arrival
column. A 9,000-byte segment appears as 9,000 payload bytes, as in every other
tool, so merged packets remain in its output, but it lacks a packet-length
column that would show them. Given NTLFlowLyzer's column names, flowlint flags
the missing IPv6 and UDP, the split-off closing ACKs, the negative durations and
the capture time in the inter-arrival columns.

\emph{Run time.} On the MAWI slice, a backbone capture of many short flows, it
took 7,536~s, against 8--213~s for every other extractor except the Python
port (1,586~s, median of three), and its processes
peaked at 25~GiB of memory. Two causes are in the code. Feature extraction for
nearly all flows runs as a single task after parsing, so added workers
did not shorten the run, and every flow that ends triggers a scan of all open flows. With those two
changed, and every row unchanged, the same run took 1,875~s and 6~GiB. On testbed traffic the cost is modest,
21~minutes for the first hour of CIC-IDS2017's Monday and 11 with the change.

Shafi et al.\ present NTLFlowLyzer as ``a more efficient and accurate tool''
than CICFlowMeter~\cite[p.~8]{shafi2024ntlflowlyzer} and its flow termination
as ``a unique and novel approach''~\cite[p.~9]{shafi2024ntlflowlyzer}. Their
paper measures neither. On my inputs its termination rules are those of
NetFlow and CICFlowMeter with the final ACK split off, and on the backbone slice
it is the slowest extractor I ran.

Rashed et al.'s four MQTT datasets show the split independently. On normal
traffic NTLFlowLyzer wrote twice Zeek's flows (59,586 against 30,012), one extra
row per closed connection, and on slow-rate captures, where connections stay
open, the same number~\cite{rashed2026mqtt}.

\subsection{Patched extractors}\label{sec:patchedres}
Faults found along the way were fixed in three extractors, and CICFlowMeter's
features were ported to a fourth, Flow::Meter~\cite{flowmeter2026}, a compiled
Zeek plugin written with an AI coding assistant. The changes and their run times are in Tables~\Sref{stab:patches} and~\Sref{stab:patchedperf} of the
supplementary material, and the fixes are published with my code.

The CICFlowMeter fixes change which traffic gets rows. With them, V4 writes 21.5\%
of H+'s flows on the MAWI slice instead of 8.7\% (Table~\Sref{stab:sametraffic} of the supplementary material), and H+ adds the IPv6 flows to Huang
et al.'s line. CICFlowMeter also keeps every packet of a flow in memory until
the flow ends. On a 15-minute MAWI trace of 11~million packets, Huang et al.'s
line ran for 189~s with a live heap of 18.5~GiB that kept growing. My memory
patch took 132~s and a level 6.8~GiB for the same 2,291,532 rows, 0.27\% of
which differ, only in their retransmission counts. These numbers give a measured reason where the literature asserts one~\cite{komisarek2022refined}.

The zeek-flowmeter fixes change values, not flows. Flow::Meter runs inside Zeek
and writes one row per Zeek connection. Loading it changed none of Zeek's
connections: on the five CIC-IDS2017 captures, Zeek's connection log with and
without it agrees on 13 fields for all 2,119,209 connections. Flow::Meter also
counts each connection's packets itself, and its counts match Zeek's except on
2,356 NetBIOS connections. There the capture holds one packet twice, and Zeek,
after swapping the two endpoints, counts one copy in each direction. Flow::Meter
decides the endpoints when the connection ends and counts both copies from the
host that sent them. With a setting that reproduces the script's definitions, its
packet, flag and length values equal the fixed script's on all but 102 of the
2,110,405 connections without truncated packets or changed roles. Timing
differs where the two define an active period differently. Flow::Meter counts
a final active period of a single packet, such as a closing RST more than 5~s
after the rest, and the script does not (56,617 connections on Friday). On
these captures Flow::Meter took 558~s and 0.26~GiB, against 503~s for Zeek alone
and 2,428~s for the fixed script.

\subsection{What the extractors show}\label{sec:extsummary}
Of the extractors I ran, Zeek is the strongest base for a flow dataset. It writes every
kind of traffic in Table~\ref{tab:coverage}, opens tunnels, takes packet
lengths from the IP header when a capture is truncated, and is the fastest
complete extractor I ran. zeek-flowmeter adds CICFlowMeter's features to Zeek,
correct once two small faults are fixed, at about five times Zeek's run time.
Flow::Meter gives the same values at about 1.1 times
(Section~\ref{sec:patchedres}). Zeek's
remaining differences from the others are definitions, not faults. It writes
retried connection attempts as separate connections and ICMPv6 error messages
without a separate connection, follows the connection inside a tunnel
instead of the tunnel, and guesses the direction of a connection seen
mid-stream from its ports.

\section{Public datasets}\label{sec:public}

This section reports what the checks found in the public datasets:
CIC-IDS2017 against its published correction, then the Level~1 verdicts and the
Level~2 label effects. Results not covered by a record made before the dataset
was opened are marked exploratory.

\subsection{Calibration on CIC-IDS2017}\label{sec:calibration}
CIC-IDS2017 is the one dataset with a published correction, so it calibrates
the checks. Engelen et al.\ re-extracted it with the first-FIN fault fixed~\cite{engelen2021troubleshooting}. In the released version, 1,033,820 TCP rows
reuse a 5-tuple seen earlier in either direction; in the corrected version, 303,708. The difference,
730,112 rows, is within 0.02\% of the 730,005 flows the correction removed.

On synthetic input, the closest public V3 build reproduces the dataset's other
oddities, so they come from the extractor itself. The SYN count is zero on 92.8\% of the TCP rows, the
timestamps lost their AM/PM marker, ICMP and one-packet flows are missing, and
ARP frames appear as IPv4 rows. Engelen et al.'s version fixes the SYN count
but keeps the ARP rows and the missing ICMP, since it went through the same
packet layer.

Two findings concern the files rather than the extractor. The web-attack labels
are written in Windows-1252, so a UTF-8 reader that skips invalid rows silently
loses all 2,180 web-attack rows. One file, Friday afternoon's DDoS, is the only one written with plain digits where the others use Java's notation, so it
was saved by a different program.

\subsection{Level 1: lineage, faults and file handling}\label{sec:heldout}

Table~\ref{tab:datasets} shows the lineage and the main faults of every public dataset. The full matrix, with every check and the controls, is in the supplementary material (Fig.~\Sref{sfig:verdicts}), ordered by how much
each check's verdict tells about the extractor.

Of the 14 datasets
from the CICFlowMeter family and NTLFlowLyzer, 12 have no IPv6 rows, and only LSPR23~\cite{dijk2024lspr23} and LSPR24~\cite{dijk2025lspr24} show any. The CSV cannot tell whether a testbed carried no IPv6 or the extractor
dropped it, since V3 and stock V4 skip IPv6 unless it is enabled, so models
trained on these datasets have not seen IPv6 either way. CIC-IDS2017's captures
do carry it. Zeek finds 2,845 IPv6 connections, all link-local multicast, and
V3 drops every one.

The same holds outside TCP and UDP. In the MAWI slice, 41\% of Zeek's connections are ICMP and 2.4\% of
the bytes belong to other IP protocols, mostly IPsec. V3 and stock V4 write
neither. LSPR23 and LSPR24 carry SCTP, OSPF and IGMP flows, so attacks on 5G
signaling or routing can appear in them.

The corrected releases fix what their extractor fixed. Engelen et al.'s and Liu et al.'s versions no
longer split connections at the first FIN or break the SYN counter, and Liu et
al.'s also writes ICMP. No correction can change what the capture or a dropped packet type caused, so
the missing IPv6, the missing one-packet flows and the oversized packets stay. One day of LYCOS-IDS2017~\cite{rosay2021lycos},
written by its authors' own extractor and used in development, keeps all
three. TRUSTLab~\cite{villafranca2026trustlab,cano2026trustlab}, also used in development, matches no lineage
the checks know.

\begin{table}[tbp]
\centering
\caption{The public datasets: lineage and the main faults.}
\label{tab:datasets}
\footnotesize
\setlength{\tabcolsep}{3pt}
\begin{tabular}{@{}llcccccccL{0.24\textwidth}@{}}
\toprule
Dataset & Lineage & \rotatebox{90}{Oversized} & \rotatebox{90}{First FIN} & \rotatebox{90}{ACK split} & \rotatebox{90}{SYN} & \rotatebox{90}{No ICMP} & \rotatebox{90}{No 1-packet} & \rotatebox{90}{Time} & File handling \\
\midrule
CIC-IDS2017 & V3 & \textbf{F} & \textbf{F} & $\cdot$ & \textbf{F} & \textbf{F} & \textbf{F} & $\cdot$ & one file by another program \\
\quad Engelen et al. & Engelen & \textbf{F} & $\cdot$ & $\cdot$ & $\cdot$ & \textbf{F} & \textbf{F} & $\cdot$ & -- \\
\quad Liu et al. & Engelen & \textbf{F} & $\cdot$ & $\cdot$ & $\cdot$ & $\cdot$ & \textbf{F} & $\cdot$ & -- \\
\quad LYCOS (Monday) & LycoSTand & \textbf{F} & $\cdot$ & $\cdot$ & $\cdot$ & $\cdot$ & \textbf{F} & $\cdot$ & -- \\
\quad BCCC & NTL & -- & \textbf{F}$^f$ & \textbf{F} & $\cdot$ & $\cdot^e$ & $\cdot$ & \textbf{F} & -- \\
CSE-CIC-IDS2018 & V3 & \textbf{F} & \textbf{F} & $\cdot$ & \textbf{F} & \textbf{F} & \textbf{F} & $\cdot$ & spreadsheet; joined blocks \\
\quad Liu et al. & Engelen & \textbf{F} & $\cdot$ & $\cdot$ & $\cdot$ & $\cdot$ & \textbf{F} & $\cdot$ & -- \\
\quad BCCC & NTL & -- & $\cdot$ & \textbf{F} & $\cdot$ & $\cdot^e$ & $\cdot$ & \textbf{F} & -- \\
CIC-DDoS2019 & V3 & \textbf{F} & $\cdot$ & $\cdot$ & \textbf{F} & \textbf{F} & \textbf{F} & $\cdot$ & pandas; joined pieces \\
InSDN & Java CIC & \textbf{F} & \textbf{F} & $\cdot$ & \textbf{F} & \textbf{F} & \textbf{F} & $\cdot$ & spreadsheet, then pandas \\
CIPMAIDS2023-1 & V4 & \textbf{F} & \textbf{F} & $\cdot$ & $\cdot$ & \textbf{F} & \textbf{F} & \textbf{F} & rounded to 3 digits \\
CIPMAIDS2023-2 & V4 & \textbf{F} & \textbf{F} & $\cdot$ & $\cdot$ & \textbf{F} & \textbf{F} & \textbf{F} & -- \\
CRCDDoS2022 & Py names$^a$ & \textbf{F} & $\cdot$ & $\cdot$ & \textbf{F} & \textbf{F} & $\cdot$ & $\cdot$ & spreadsheet; labels shifted \\
TRUSTLab & --$^a$ & \textbf{F} & $\cdot$ & $\cdot$ & $\cdot$ & $\cdot$ & $\cdot$ & $\cdot$ & -- \\
LSPR23, LSPR24 & LSPR fork$^b$ & $\cdot$ & $\cdot$ & $\cdot$ & $\cdot$ & $\cdot$ & $\cdot$ & $\cdot$ & -- \\
CIC-IoT2023 & 10-packet$^c$ & -- & -- & -- & -- & -- & -- & -- & -- \\
HIKARI-2021 & zeek-flowmeter & \textbf{F} & --$^d$ & -- & -- & -- & $\cdot$ & -- & pandas \\
\bottomrule
\multicolumn{10}{@{}p{0.97\textwidth}@{}}{\textbf{F}: the check fires; $\cdot$: clean; --: not applicable or, for file handling, none found. Oversized: packets longer than an Ethernet frame. ACK split: the closing ACK as a flow of its own. SYN: the SYN counter broken. Time: capture time in feature columns. $^a$ Described as CICFlowMeter; its rows behave like no extractor I ran. $^b$ CICFlowMeter as modified by the datasets' authors, who added features such as the service and Zeek's connection state~\cite{dijk2024lspr23}. I found no public release of the modified code. TCP flags and windows of IPv6 rows all zero. $^c$ Not flows: each row averages consecutive packets. $^d$ No protocol column. $^e$ Clean only because the check looks for ICMP written as protocol 0, and NTLFlowLyzer writes no ICMP row at all. $^f$ Mostly NTLFlowLyzer's split-off final packet after a reset.} \\
\end{tabular}
\end{table}

\emph{CSE-CIC-IDS2018.} The checks find a Java CICFlowMeter with a 12-hour clock
without AM/PM. The SYN count is zero on 94.0\%
of TCP rows, and in the Tuesday file, the only one with addresses, 38.7\% of TCP
rows are cut at the first FIN.
Seven of the ten files have exactly the
spreadsheet row cap of 1,048,575 rows, 410,707 rows are exact duplicates, and
the Tuesday file is an attack block with CRLF line endings joined to a benign
block with LF endings, its clock restarting where they meet. The captures are
public, and Liu et al.\ re-extracted them~\cite{liu2022error}.

\emph{Five more datasets.} CIC-DDoS2019~\cite{sharafaldin2019ddos} is V3
output, and InSDN~\cite{elsayed2020insdn} also carries a Java CICFlowMeter's faults
(Table~\ref{tab:datasets}).
CIC-DDoS2019 was re-saved with pandas,
which left its index as the first column and rewrote its timestamps. In CIPMAIDS2023-1~\cite{ali2023cipmaids}, the SYN count is zero on 29.6\% of TCP rows (under the check's 50\% threshold, hence clean in Table~\ref{tab:datasets}), and how many
rows this fault touches depends on the traffic mix. The release's second
dataset, CIPMAIDS2023-2 (exploratory), has the same faults, and in both, three idle-time
columns hold the row's own capture time in about 1.7\% of sampled rows, the Time
entry in Table~\ref{tab:datasets}. The checks correctly found that CIC-IoT2023~\cite{neto2023ciciot} is not
CICFlowMeter output.
Its own extractor~\cite{ciciot2023pcap2csv} writes no flows. Each row averages
consecutive packets of the capture, whatever connections they belong to, over a
window of 100 packets in every DoS, DDoS and Mirai class and 10 in every other
class (exploratory; the published code uses 10 throughout). The column that
holds the window size separates the floods from benign traffic on its own.
The registered predictions for CRCDDoS2022~\cite{hadi2022crcddos} could not be tested. Its paper says CICFlowMeter, its CSVs carry the Python port's column
names, and its rows behave like none of the extractors I ran (40\% one-packet
flows, every one-way two-packet flow at a single instant, the SYN count zero on
all TCP rows).

\emph{Two datasets opened last.} BCCC-CSE-CIC-IDS2018~\cite{bccc2025site2018}
and HIKARI-2021~\cite{ferriyan2021hikari} were downloaded only after the checks
were frozen and their verdicts predicted. BCCC's re-extraction of
CSE-CIC-IDS2018 has NTLFlowLyzer's faults on all ten days. From the CSV alone,
flowlint marks 14--31\% of the TCP rows as split-off final ACKs, 22--38\% of
the rows carry their capture time in 18 columns, and there are no UDP, ICMP or
IPv6 rows. Its 323 columns are
exactly those of NTLFlowLyzer commit 36e8824, pushed in April 2024, seven weeks after the February 2024 dates in BCCC's archives (exploratory). HIKARI-2021 is zeek-flowmeter
output, and its handshake rows show that version's swapped CWR and ECE counts, with
more CWR than ECE in 669 of the 680 that carry ECN flags. HIKARI-2021 has 7,946 IPv6 rows, and 138 of them are ICMPv6 multicast listener reports, which I had
predicted absent.

\emph{Post-processing.} The exploratory post-processing checks find files
handled by more programs than the extractor (Table~\ref{tab:datasets}). In CIC-DDoS2019's \texttt{Syn.csv},
one column holds large values in both Java's and Python's notation, so pieces
handled differently were joined. A spreadsheet shifted 119 of
CRCDDoS2022's labels into numbers such as \texttt{1.62E+15}, and
CIPMAIDS2023-1's large values were rounded to three significant digits. Apart
from these two, such steps leave the values intact, but reproducing a dataset
requires the whole toolchain, from the extractor to the last re-save.

\subsection{Level 2: artifacts that follow labels and hosts}\label{sec:level2}
The split flag was first compared with a known answer, the rows Engelen et al.\
removed per label from CIC-IDS2017. It agrees within three points for brute
force, DoS Hulk, GoldenEye and PortScan, but marks 33.2\% of slowloris rows
against 1.5\% removed.

An exploratory run
found the reason. The flag marks any short row without a SYN on a 5-tuple
already seen, which includes the later rows of slow connections. Requiring the
row to start within 5~s of the earlier row's end brings both slow
attacks, slowloris and Slowhttptest, within a point of Engelen et al.'s removals. A condition on the
FIN cannot be used, because V3's FIN count is broken. The benign share cannot be
checked this way, since Engelen et al.'s counts are net of rows the correction
moved into the benign class. Only the packet capture can tell these rows apart.

Re-extraction gives that answer per row. I matched the released rows to Zeek's
connections for the same captures on 5-tuple and start minute, the CSV's
resolution, and 92.1\% of the TCP rows matched exactly one connection. On
connections shorter than the 118~s flow timeout, the flag with the 5~s
condition is wrong on 17 of its 541,641 rows (precision 1.000) and finds
82.4\% of the pieces. The flag misses most of DDoS. Nine in ten DDoS connections are
split, and the flag finds 19\% of their pieces, so both the flag and Engelen et
al.'s removals (25.7\% of DDoS rows) undercount them.

\emph{Labels.} Across the seven datasets of the registered Level~2 analysis, the flagged rows follow the labels in 15 of 17
dataset--flag pairs, 8 of 10 without the split flag (Table~\ref{tab:level2}).
Exact duplicates are mostly attacks in CSE-CIC-IDS2018. In CIC-DDoS2019, which is 99.8\% attacks, no flag can
concentrate them further. Zero-duration rows with infinite rates are mostly
benign in CSE-CIC-IDS2018.

\emph{Oversized packets.} The clearest result concerns packets longer than an Ethernet frame. In Liu et
al.'s corrected CIC-IDS2017~\cite{liu2022error}, 99.98\% of the DoS Hulk and DDoS
rows contain such a packet, against
12.5\% of the benign rows. One column nearly separates
these attacks from benign traffic, and it records how the traffic was captured.
Liu et al.'s fix for the zero-length packets leaves all these rows as
they were.

The rows also follow hosts. In Engelen et al.'s version, read
without labels, nearly 60\% of the rows from the firewall that the external
attacks enter through and of the rows to the attacked web server carry such a
packet, against 12\% elsewhere. In five of the six datasets of the registered analysis where at
least 1,000 rows have such a packet, the host or network with the most of
them clearly differs from the rest. The exception is CSE-CIC-IDS2018, with few such rows. Where a single server
offloads, the rows gather on one host. In CIC-DDoS2019 they gather on a network instead: one /24 has 98.8\% of the oversized rows against
31\% for its busiest host, as a capture point or offloading segment would produce.
Four adjacent hosts have 97.6\% (exploratory, Table~\Sref{stab:prefix} of the supplementary
material).

\emph{USB-IDS-1.} I also ran flowlint v4.0 and the Level~2 flags on
USB-\mbox{IDS-1}~\cite{catillo2021usbids}, in its January 2022 release (exploratory). D'hooge et al.\ found that one comparison on its
forward initial window separates the classes with an AUROC of
0.999~\cite{dhooge2023castles}. Every attack row comes from one host, and 99.8\% of them have
an initial window of 29,200 bytes. The benign rows come from other clients, whose addresses
the release masks, and 99.96\% of their TCP rows have 16,060 bytes. The sending host's
operating system sets this window, so the rule tells the machines apart, not the attacks.
Oversized packets follow the labels too: 97\% of the benign rows carry one, against at most
1\% of the TCP-flood and slow-attack rows.

\emph{Zeroed IPv6 fields.} LSPR23 and LSPR24 are rare among public flow datasets in carrying IPv6, 26\% and
38\% of their rows, from an exercise with real attackers. The extractor fork
behind them never reads the TCP flags or window of an IPv6 packet. In both
years, every TCP row with all flags and windows zero is IPv6, so the zeros
encode the address family even after the address columns are dropped. In
LSPR23 these rows also follow the labels; in LSPR24 they do not.

\emph{NTLFlowLyzer's dataset.} BCCC-CIC-IDS2017 is the CIC-IDS2017 captures
re-extracted with NTLFlowLyzer~\cite{shafi2024ntlflowlyzer}, as published on
BCCC's site~\cite{bccc2025site}. BCCC states neither the version nor the
settings. Matching its rows to Zeek's connections gives both its Level~1 faults
and per-row ground truth for the flags, so both levels are reported here.

I re-extracted the captures with the first release (V1.0, November
2023) and with current code, and matched the rows on 5-tuple and start time to
the microsecond. V1.0 with the configuration file it ships reproduces the TCP rows,
all but three, and fewer than one in 10,000 differ from the published row in
some column. Current code differs on 42--46\% of the
rows, because later commits changed the payload and segment-size features, and
either version's default timeouts join about 0.5\% of the rows the release
splits.

The release also has 820,013 UDP rows, which no public version writes.
V1.0 has a UDP path, but the test that admits UDP packets is commented out, and
as written it names a class that does not exist. Later code dropped the path. With the UDP test enabled, V1.0
also writes every published UDP row (exploratory).

The release's timestamps are local time, one hour behind the published attack
schedule, so the captures were made in Atlantic time and extracted in Eastern
time. Its Thursday ends at 11:00. The afternoon, about 221,000 TCP rows of
V1.0's output including the infiltration attack, is not in the release.

Against Zeek's connections for the same traffic, every published row belongs to
a connection, so the faults can be counted rather than inferred from the CSV.
Final ACKs split off after both FINs are 17.3\% of the TCP rows.
A further 13\% are a lone RST after the connection has
ended, the same fault triggered by a reset, mostly on Wednesday with
DoS Hulk. From the CSV alone, flowlint's check for split-off final ACKs flags
24.4\% of the TCP rows. It finds 99.4\% of the final ACKs, and nearly all its
other flags are these resets, so 99.6\% of what it flags is a piece of a split
connection (exploratory).
Every one-packet row, and no other, carries its capture time as every
inter-arrival statistic, 12.9--28.6\% of a day's rows. None of Zeek's
IPv6 connections and none of its ICMP connections has a row. The UDP rows are
complete, but V1.0's 300~s activity timeout merges what Zeek, with 60~s, writes
as separate connections.

Both flags follow the labels: port scans, DDoS, GoldenEye, Botnet and Slowloris
clearly differ on the split flag, and SSH brute force and the web attacks among
others on the time flag. Brute-force rows are split about as often as benign rows, 52\% of which are split here, against
19.7\% in Engelen et al.'s count for the original release.

The web attacks show
the fault most plainly. Every XSS, web brute-force and
SQL-injection connection appears as exactly two rows, the second a
split-off final ACK that carries the attack's time in its inter-arrival
columns. Jiwueze and Varol credit better detection of
XSS and SQL injection on this dataset to its larger attack classes~\cite{jiwueze2026comparative}, but half of those rows are the artifact. In CIC-IDS2017 the
attacks run in separate hours, and in most hours a fifth of the rows contain
the time, so for those rows the columns record the attack schedule.

\begin{table}[tbp]
\centering
\caption{Level~2 results.}
\label{tab:level2}
\footnotesize
\begin{tabular}{@{}L{0.33\textwidth}L{0.6\textwidth}@{}}
\toprule
Question & Evidence \\
\midrule
Split flag against a known answer (CIC-IDS2017, Engelen et al.'s Table~I) & within 3 points for brute force, Hulk, GoldenEye, PortScan; DDoS 18.1\% vs 25.7\%; slowloris 33.2\% vs 1.5\%, Slowhttptest 22.9\% vs 7.1\%, benign 46.4\% vs 19.7\% \\
Split flag with the 5~s condition against Zeek's connections (CIC-IDS2017) & precision 1.000, recall 0.824; DDoS recall 0.19 \\
Zeroed IPv6 TCP fields, LSPR23 and LSPR24 & 100\% of all-zero TCP rows are IPv6 in both years; follow the label in LSPR23, not LSPR24 \\
Does some label clearly differ, per dataset and flag & 15 of 17 pairs (8 of 10 without the split flag) \\
Attacks among exact duplicates & CSE-CIC-IDS2018 95.9\% vs 14.9\%; CIC-DDoS2019 99.1\% vs 99.8\% \\
Attacks among zero-duration rows & CSE-CIC-IDS2018 1.4\% vs 17.0\%; CIC-DDoS2019 99.9\% vs 99.8\% \\
Packets above 1,514 bytes, Liu et al.'s CIC-IDS2017 & DoS Hulk 100.0\%, DDoS 100.0\%, GoldenEye 99.9\% vs benign 12.5\%; PortScan 0.1\% \\
Packets above 1,514 bytes follow hosts & 5 of 6 datasets (not CSE-CIC-IDS2018, 1,325 such rows) \\
\bottomrule
\multicolumn{2}{@{}p{0.97\textwidth}@{}}{Shares of rows; ``vs'' compares with the rest of the dataset or, for the known answer, with Engelen et al.'s removed rows.} \\
\end{tabular}
\end{table}

\section{Discussion}\label{sec:discussion}
\subsection{What a dataset user can do}\label{sec:limits}
Calibrating the checks against controls and testing them on held-out data was
done once, in this paper. A dataset user only has to run the linter on the dataset at hand and test whether its flagged rows or
hosts line up with the labels and the train/test split. Table~\ref{tab:limits}
says what to do with each finding.

Table~\ref{tab:limits} sorts the findings by what the CSV can show. Some faults
are certain from the file alone. A counter that is zero on nine rows in ten is
broken, and a label the reader cannot decode is lost. Others the CSV can only
flag, and the packet capture settles them.

\begin{table}[tbp]
\centering
\caption{What a released CSV shows, and what a user can do about it.}
\label{tab:limits}
\footnotesize
\begin{tabular}{@{}L{0.47\textwidth}L{0.47\textwidth}@{}}
\toprule
Finding & What to do \\
\midrule
\multicolumn{2}{@{}l}{\emph{Certain from the CSV}} \\
SYN and FIN counters broken (V3: SYN 0 on 92.8\% of TCP rows, FIN nonzero on only 5.5\%) & drop the flag-count columns \\ \addlinespace
ICMP written as protocol 0; IPv6 TCP flags and windows zeroed & drop protocol-0 rows, or the zeroed fields when addresses are dropped \\ \addlinespace
Exact duplicate rows & deduplicate before splitting into training and test sets \\ \addlinespace
NaN or infinite rates & decide explicitly how to handle them \\ \addlinespace
Labels in a non-UTF-8 encoding & read the file in its encoding (CIC-IDS2017: Windows-1252) \\ \addlinespace
Labels shifted into numbers by a spreadsheet & drop those rows \\
\midrule
\multicolumn{2}{@{}l}{\emph{Flagged by the CSV, to be checked}} \\
Short rows on a 5-tuple already seen (split flows, or later rows of a slow connection) & ignore them, which may itself change your results, or re-extract with a corrected release \\ \addlinespace
Packets above 1,514 bytes & check whether they concentrate on hosts or networks; if so, do not use the packet-length features \\ \addlinespace
Durations piling up at the flow timeout & treat duration as capped at the timeout \\ \addlinespace
One-way two-packet flows with both packets at one instant (a packet captured twice by merged captures, or counted twice by the extractor) & check whether the captures overlap; deduplicate packets and re-extract \\ \addlinespace
Connections cut at capture-file boundaries (rows starting without a handshake at the full hour) & re-extract from the merged capture, or treat such rows as continuations and guess their direction from the ports (low port as the server), as Zeek does with connections it joins mid-stream \\
\bottomrule
\end{tabular}
\end{table}

The checks here cover what the extractor and the file did. A dataset user
should also run the basic analyses that apply to any labeled data, several of
which Arp et al.\ list as common pitfalls in security research~\cite{arp2022dos}.
For every column, how well does that column alone separate each label? A
column that nearly separates one, as the oversized packets do for DoS Hulk, is
either the attack or an artifact, and the user has to know which. Do rows that
differ only in their timestamp or flow ID fall on both sides of the train/test
split? Do the attacks have hours or hosts to themselves, as in CIC-IDS2017, so that a random
split leaks the schedule or the attacker's address into the test set?
Dropping the address columns does not remove the host, since columns such as
the packet sizes carry it. Which
columns are constant, duplicated or functions of others? And how many rows does
each label have? A label with 21 rows supports no per-class claim.

\subsection{For dataset authors}\label{sec:authors}
Name the extractor line, its commit and its
settings. Better still, the extractor should write them itself, next to every output, as
a pcapng file records the program that wrote it and the capture
filter~\cite{pcapng}, and as IPFIX exporters can send their active and idle
timeouts in options records~\cite{rfc7011}. Flow::Meter writes its version and
every setting that shapes its numbers to a separate log. The CICFlowMeter
lines and NTLFlowLyzer write none. Publish the captures, or at least canary flows: a published set of
synthetic flows injected before extraction, with the rows they should produce.
Turn IPv6 on. ``CICFlowMeter'' names a family, and the datasets show why the
member matters. InSDN states no version, and its timestamps match neither V3
nor V4. CRCDDoS2022's paper names CICFlowMeter while its files carry the Python
port's column names. CIPMAIDS2023-1's ``Cicflowmeter-4'' is the most specific
statement among them.

Finally, run flowlint on the released files before publishing them. Most of
what it flags is cheaper to fix, or at least to state, before the first user
finds it.

\subsection{Which extractor}\label{sec:patched}
The released CICFlowMeter lines are unmaintained, faulty in ways that change
what their columns mean, and keep every packet of a flow in memory, and their
original author has moved to a new tool with faults of its
own~\cite{shafi2024ntlflowlyzer}. Whoever keeps the CIC feature set needs a
maintained extractor behind it. I publish my fixes as prior art and do not
maintain a fork. For a dataset extracted today I would choose Zeek
(Section~\ref{sec:extsummary}), with the fixed zeek-flowmeter where a small
script must be easy to audit, and, once it has seen wider use,
Flow::Meter~\cite{flowmeter2026} for large captures.

Flow::Meter still computes CICFlowMeter's feature set. The other way is to
drop that set and learn from what production networks already write: Zeek's
connection log, Suricata's~\cite{suricata} flow records and NetFlow/IPFIX exports. They come in
real time at no extra cost, from tools that are intrusion detection systems
themselves. Whether their features serve learning-based detection as well is
the next question worth answering.

These tools need linting too. Zeek or Arkime run over hourly captures carry the
rotation split into their logs unless they read the joined capture. NetFlow
exporters cut flows at their active and inactive timeouts, lose short flows to
sampling and records to export loss, expire flows early when their cache
fills, and write one direction per record. Hardware exporters count packets as
forwarded, while software exporters on a host see the same merged packets as a
capture does. The method applies, with a different list of checks. The post-processing checks carry over unchanged, because spreadsheets, pandas and
text encodings leave the same traces whatever wrote the file.

\subsection{How the faults were found}\label{sec:found}
The faults came from four sources, and each found some that the others missed:
earlier reports, test captures with a known result, two implementations run on
the same traffic, and checks on the table (Table~\Sref{stab:sources} of the supplementary
material). The swapped CWR and ECE counts in zeek-flowmeter passed through the
last three. A comparison found them, a test capture now covers them, and a check
finds them from the table alone. Re-extracting a dataset from its captures, as
for CIC-IDS2017 and BCCC-CIC-IDS2017, then tests the checks row by row. The test
captures and the checks are released as a test suite for flow extractors. The suite covers the cases I thought of.

\subsection{Limitations and future work}\label{sec:limitations}
Level~2 measures whether artifacts follow labels, not
whether a given model uses them. Effects on models are measured elsewhere~\cite{engelen2021troubleshooting,huang2026packet}. The flags are inferences from
the CSV, as the split-flow case shows. The datasets share tools and are not
independent samples. Rule~2 should be used only where a dataset has enough benign rows, and the
split flag's missed DDoS pieces need a closer look.

Other CICFlowMeter
datasets in the surveys are next, such as TII-SSRC-23, FLNET2023,
OD-IDS2022, ROSIDS23 and IoTID20~\cite{goldschmidt2025survey}. New checks are needed for
Zeek and NetFlow/IPFIX output, for Argus, behind UNSW-NB15 and
Bot-IoT~\cite{mondragon2025advanced}, and for whatever the next extractor gets
wrong. Protocols other than TCP and UDP, such as SCTP in 5G cores and the
routing protocols, need their own features, and today's feature sets reduce
them to packet and byte counts. Some attacks are not connections at all. In
a small exploratory test, ARP spoofing appeared only in Argus's output, a flood
of fragments that never completed appeared in every extractor's output except
Zeek's, which holds fragments until they can be reassembled, and V3 and V4
wrote nothing for a SYN flood from spoofed sources, since each of its rows
would hold one packet. Which attacks a flow dataset can represent at all, and
with which extractor, needs a separate study.

Many of the current checks could also be stated as the symptom alone,
independent of the extractor, as the checks for UDP rows (V3), capture times in feature columns (E11, E12) and the generic checks G1--G3 already are. A third level of checks
could automate the analyses listed in Section~\ref{sec:limits}: Level~2's
comparison with the labels, run on every column instead of nine flags, and
tests of the train/test split for near-duplicates and for shared hours and
hosts.

\section{Conclusions}\label{sec:conclusions}
A released flow dataset shows much of what its extractor and its later handling
did, from the feature table alone. On public datasets, the checks identified the
extractor lineage, counted the rows its faults produced and found what happened to the file.
Against re-extracted captures, the split flag was right on all but 17 of
541,641 rows, and public NTLFlowLyzer code reproduced BCCC-CIC-IDS2017 row for
row, faults included. The rows produced by extractor faults follow the labels in 15 of 17
dataset--flag pairs, and in the current corrected CIC-IDS2017 a single column
recording the capture setup nearly separates the high-rate DoS attacks from benign
traffic.

Run on the same traffic, the extractors differ in what a flow is and in which
traffic they write. Zeek writes all of it, the fixed zeek-flowmeter adds
CICFlowMeter's features at an acceptable cost, and Flow::Meter does the same
faster. The differences left between Zeek and the others follow from how each
defines a flow.

Where the CSV is not enough, the linter says so, and the packet capture
settles it. Dataset authors can make both easier by naming the extractor, its
version and its settings. Dataset users can run the checks before they train.

\section*{Data and code availability}
flowlint is at \url{https://github.com/ouspg/flowlint}, and the version reported
here, v4.0, is archived on Zenodo~\cite{flowlint2026v40}. Its test
captures, the scripts behind the numbers in this paper and flowlint's report for
every dataset are at \url{https://github.com/ouspg/flowlint-repro},
archived on Zenodo~\cite{flowlintrepro2026}. That repository builds each extractor I ran in a container
from a base image pinned by digest and lists the SHA-256 of every input, so a
change to an extractor can be rerun and diffed. Flow::Meter is at
\url{https://github.com/ouspg/zeek-flowmeter-native}. The five frozen-release evaluations are registered at osf.io/hq56k, osf.io/3xmbp, osf.io/qtynj, osf.io/r94pw and
osf.io/tbrxe. The supplementary material lists every prediction and its
outcome, the checks and the synthetic cases. The datasets are cited, not redistributed.

\section*{Declaration of generative AI and AI-assisted technologies in the writing process}
During the preparation of this work the author used Claude (Anthropic), through
Claude Code, to write software (flowlint and Flow::Meter) and analysis code, to
run the analyses, and to draft and edit text. The author also used Gemini
(Google) to review the manuscript. After using these tools,
the author reviewed and edited the content as needed and takes full
responsibility for the content of the published article.

\bibliographystyle{elsarticle-num}

\bibliography{refs}

\end{document}